\documentclass[journal]{IEEEtran}

\usepackage{amsmath,amsfonts,amssymb}
\usepackage{algorithm}
\usepackage{algpseudocode}
\usepackage{array}
\usepackage{textcomp}
\usepackage{stfloats}
\usepackage{url}
\usepackage{graphicx}
\usepackage{cite}
\usepackage{booktabs}

\newtheorem{proposition}{Proposition}
\newtheorem{corollary}{Corollary}
\newtheorem{remark}{Remark}

\begin{document}

\title{Learning to Coexist: Asymmetrically Constrained Multi-Agent Reinforcement Learning for Conflicting Applications in Open RAN}

\author{Yeonseo~Jeong,~\IEEEmembership{Graduate Student Member,~IEEE}, Wonhyeok~Ko,~\IEEEmembership{Graduate Student Member,~IEEE}, and Songnam~Hong,~\IEEEmembership{Senior Member,~IEEE}%
\thanks{Y. Jeong and S. Hong are with the Department of Electronic Engineering, Hanyang University, Seoul, Korea (e-mail: wjddustj225@hanyang.ac.kr; snhong@hanyang.ac.kr). W. Ko and S. Hong are with the Department of AI-Semiconductor, Hanyang University, Seoul,
Korea (e-mail: blackhawk77@hanyang.ac.kr). Corresponding author: Songnam Hong.}%
\thanks{This work was supported by Samsung Electronics Co., Ltd. The authors thank Dr. Hyung-Taig Lim of Samsung Electronics for helpful discussions. A preliminary version of this work, titled Coexistence by Asymmetric Constraint: Decentralized Learning of Energy Saving and Load Balancing in Open RAN, has been submitted to IEEE ICC 2027.}}

\maketitle

\begin{abstract}
In Open RAN, energy saving and load balancing operate as separate applications with different objectives and control time scales. Their actions are coupled through cell loads, so independently selected control decisions can conflict and degrade service. Our analysis shows that myopic control can cause persistent conflict even when service-feasible operation is possible, and that load observations alone are insufficient to predict the service impact of cell deactivation. To account for these interactions while preserving the applications' distinct objectives, we formulate coexistence as an asymmetrically constrained Markov game: load balancing penalizes service degradation in its reward, whereas energy saving minimizes energy consumption subject to a service constraint. We propose ACCORD, a decentralized multi-agent reinforcement learning method in which each application learns from measured network effects using its own observations and critics and acts at its respective control time scale, without exchanging control configurations. Simulations show that ACCORD achieves greater energy saving than rule-based and partially learned alternatives while satisfying the nominal service requirement, with performance comparable to a centralized controller. Energy-saving and load-balancing agents paired across separate training runs also achieve performance comparable to jointly trained pairs after recalibration and validation.
\end{abstract}


\section{Introduction}
\label{sec:introduction}

\IEEEPARstart{E}{nergy} efficiency is a central objective in radio access networks (RANs). Cell sleep modes reduce consumption during low demand by transferring users to neighboring cells~\cite{lopez2022survey}. Dense deployments provide overlapping coverage, but the cells that can be deactivated depend on both diurnal traffic variations and the spatial distribution of demand.

Open RAN (O-RAN) makes these decisions programmable through applications on RAN Intelligent Controllers (RICs)~\cite{polese2023understanding}. An energy saving rApp (ES-rApp) on the Non-Real-Time RIC controls cell activation~\cite{oran_usecases,akman2024energy}, while a mobility load balancing xApp (MLB-xApp) on the Near-Real-Time RIC redistributes users through cell individual offsets (CIOs). These applications operate at different time scales and may come from different vendors~\cite{akman2024energy,hoffmann2024lessons}. Without explicit coordination, each observes the network effects of the other's actions but not its control parameters.

Their distinct objectives can induce conflict. After MLB relieves a congested cell, ES may interpret its reduced load as an opportunity to deactivate it. The transferred users may then overload neighboring cells, triggering reactivation and another round of load balancing. The applications interact through wireless resource demands: cell deactivation changes coverage and inter-cell interference, while CIO-based reassociation can move users to weaker links requiring more PRBs. This creates an indirect conflict in which different control parameters are coupled through channel-dependent cell loads, a recognized O-RAN challenge~\cite{polese2023understanding,hoffmann2024lessons,oran_ricarch,wadud2025mobility}. We establish conditions under which myopic control rules oscillate despite a service-feasible operating point, and develop policies that mitigate this conflict while preserving each application's objective.

\subsection{Related Work}

Related research follows two main directions: external mitigation of application conflicts and learning-based radio resource control. External mitigation assesses and arbitrates application decisions. Conflict mitigation frameworks use application priorities~\cite{adamczyk2023detection,adamczyk2023cmf}; QoS-aware schemes select compromise control values~\cite{wadud2024qacm,wadud2025mobility}; digital twins evaluate conflicting actions~\cite{giannopoulos2025comix}; and offline profiling characterizes conflicts before deployment~\cite{delprever2025pacifista,delprever2026predicting}. These approaches manage conflicts through external assessment or intervention, whereas we investigate how application policies can learn to account for their mutual effects.

Learning-based radio resource control addresses coordination through reward design, information sharing, and hierarchical architectures. Team learning with intended-action exchange~\cite{zhang2022team}, constrained learning for RAN slicing with a global critic~\cite{zangooei2024slicing}, and multi-agent scheduling~\cite{eldeeb2026offline} use common rewards to align agent objectives. Hierarchical optimization combines heuristic user association, SCA-based scheduling, and multi-agent power control with individual and common rewards~\cite{kavehmadavani2025intelligent}. Related hierarchical coordination includes MAREA, which coordinates near-real-time and real-time resource allocation for uRLLC through an xApp and a dApp~\cite{adamuz2025marea}. Our prior work, LyMARL~\cite{lymarl2026}, uses role-specific rewards and Lyapunov virtual queues to jointly learn user association and BS scheduling/activation under finite-horizon energy budgets, with centralized training and decentralized execution. Other studies learn CIO control with all cells active~\cite{alsuhli2023mobility}, activation with fixed handover rules~\cite{bordin2025drl}, or activation screening using predicted load imbalance~\cite{qazzaz2025joint}.

Our work follows the learning-based direction and focuses on coexistence between ES and MLB applications with conflicting objectives and different control time scales. The central design question is how to couple these applications through a service requirement while preserving their individual objectives. Our approach formulates this coupling asymmetrically: MLB penalizes service degradation in its reward, whereas ES minimizes energy consumption subject to a service constraint. Both agents are trained concurrently using their own observations and critics, without a shared reward, a centralized critic, or control-configuration exchange. This design accounts for the interaction between the two learning agents and complements external mechanisms that arbitrate application decisions.

\subsection{Contributions}

We propose ACCORD, a decentralized multi-agent reinforcement learning method for ES--MLB coexistence. The main contributions are:
\begin{itemize}
\item A two-cell analysis establishes that myopic ES--MLB control can oscillate despite a service-feasible operating point, quantifies the service and switching costs under instantaneous balancing, and identifies ambiguity in post-deactivation service outcomes from load observations alone. These findings motivate modeling the applications' coupled decisions under an explicit service requirement.
\item We formulate coexistence as an asymmetrically constrained Markov game that preserves distinct application objectives: MLB penalizes service degradation in its reward, whereas ES minimizes energy consumption subject to a service constraint.
\item We design ACCORD's decentralized learning architecture to reflect this asymmetry, incorporating the service constraint through a multiplier only in the ES update. The agents use separate critics and act at distinct control time scales without exchanging control configurations. We prove preservation of the dwell-time and active-neighbor constraints and characterize execution complexity.
\item We develop a recalibration and validation procedure that adapts ES alongside a fixed MLB actor to pair agents from separate training runs. Simulations demonstrate $25.4\%$ energy savings while satisfying the nominal service requirement, with performance comparable to centralized control. Baselines and ablations validate the proposed architecture, and all tested cross-seed pairs achieve service-feasible performance comparable to jointly trained pairs after recalibration and validation.
\end{itemize}

\subsection{Organization and Notation}

The remainder of this paper is organized as follows. Section~\ref{sec:system} presents the network model, operator objective, and conflict analysis. Section~\ref{sec:game} formulates coexistence as an asymmetrically constrained Markov game. Section~\ref{sec:algorithm} develops ACCORD's decentralized learning architecture and the recalibration and validation procedure. Section~\ref{sec:evaluation} evaluates energy savings, service performance, and application coexistence through baseline comparisons and ablation studies. Section~\ref{sec:conclusion} concludes the paper.

\emph{Notation:} Boldface lowercase and uppercase letters denote vectors and matrices, respectively, and calligraphic letters denote sets. The notation $|\mathcal{A}|$ denotes the cardinality of a set $\mathcal{A}$. $\mathbb{E}[\cdot]$ denotes expectation, $\mathbf{1}[\cdot]$ denotes the indicator function, $[a]_+=\max\{a,0\}$ denotes the nonnegative part of $a$, and $\mathrm{clip}(\cdot)$ denotes projection onto a specified interval.

\section{System Model and Problem Formulation}
\label{sec:system}

We model the coupled effects of cell activation and CIO control and formulate the operator's objective.

\subsection{Network Model}
\label{subsec:networkmodel}

We consider an O-RAN-managed downlink network~\cite{oran_arch} with cells $\mathcal B=\{1,\ldots,B\}$ and UEs $\mathcal U_t$, where $U_t=|\mathcal U_t|$. Cell $b$ has $N_b$ physical resource blocks (PRBs). Slots have duration $T_0$ and index $t\ge0$. ES runs as an rApp and MLB as an xApp; the formulation depends on their update rates rather than their RIC placement.

The ES-rApp controls the on/off state of each cell through the binary vector $\mathbf{s}_t=[s_{1,t},\dots,s_{B,t}]^{\!\top}\in\{0,1\}^{B}$, where $s_{b,t}=1$ indicates that cell $b$ is active and $s_{b,t}=0$ indicates that it is in a sleep state. Let $\mathcal{B}_t^{\mathrm{on}}=\{b\in\mathcal{B}\mid s_{b,t}=1\}$ denote the set of active cells, and let $\mathcal{N}_b$ denote the cells adjacent to cell $b$, defined as those within one inter-site distance. The ES-rApp updates $\mathbf{s}_t$ every $K$ slots and holds it fixed between updates, reflecting the slower control loop of the Non-RT RIC. To limit frequent switching between active and sleep states, each cell is subject to a minimum dwell constraint
\begin{equation}
  \sum_{\tau=t-T_{\mathrm{dwell}}+1}^{t}
    \bigl|s_{b,\tau}-s_{b,\tau-1}\bigr| \le 1,
  \qquad \forall b\in\mathcal{B},\ \forall t,
  \label{eq:dwell}
\end{equation}
which permits at most one transition in any $T_{\mathrm{dwell}}$-slot window. We set $s_{b,\tau}=1$ for $\tau<0$. Although ES updates all activation decisions every $K$ slots, only cells satisfying the dwell constraint may switch; with $T_{\mathrm{dwell}}>K$, eligibility varies across epochs. The MLB-xApp updates $\boldsymbol\theta_t=[\theta_{1,t},\ldots,\theta_{B,t}]^{\!\top}\in\Theta^B$ every slot, where $\Theta=\{\theta_{\min},\theta_{\min}+\delta,\ldots,\theta_{\max}\}$ is the quantized CIO range in dB~\cite{alsuhli2023mobility}. Increasing a cell's CIO relative to its neighbors attracts edge UEs by biasing received-power-based association. Zero CIOs recover strongest-received-power association among active cells.

UE association is determined by the activation vector $\mathbf{s}_t$ and CIO vector $\boldsymbol{\theta}_t$ applied in slot $t$. Let $g_{u,b,t}$ denote the large-scale channel gain between UE $u\in\mathcal{U}_t$ and cell $b$, incorporating distance-dependent path loss and shadowing, and let $p_b=P^{\mathrm{tx}}_b/N_b$ denote the per-PRB transmit power of cell $b$, where $P^{\mathrm{tx}}_b$ is its total transmit power expressed in mW and $N_b$ is its number of PRBs. The reference signal received power (RSRP), expressed in dBm, is $\mathrm{RSRP}_{u,b,t}=10\log_{10}\!\bigl(p_b\,g_{u,b,t}\bigr)$. A UE is in coverage if at least one active cell provides an RSRP at or above $\mathrm{RSRP}^{\min}$. Accordingly, let $\mathcal{U}_t^{\mathrm{out}}=\{u\in\mathcal{U}_t\mid\max_{b\in\mathcal{B}_t^{\mathrm{on}}}\mathrm{RSRP}_{u,b,t}<\mathrm{RSRP}^{\min}\}$ denote the set of UEs in outage. Each UE in coverage associates with the active cell that maximizes the CIO-biased RSRP:
\begin{equation}
  b^{\star}(u,t)
  =\arg\max_{b\in\mathcal{B}_t^{\mathrm{on}}}
   \bigl\{\mathrm{RSRP}_{u,b,t}+\theta_{b,t}\bigr\},
  \label{eq:association}
\end{equation}
for $u\in\mathcal{U}_t\setminus\mathcal{U}_t^{\mathrm{out}}$. The set of UEs served by cell $b$ is $\mathcal{U}_{b,t}=\{u\in\mathcal{U}_t\setminus\mathcal{U}_t^{\mathrm{out}}\mid b^{\star}(u,t)=b\}$. Cell deactivation can reduce both coverage and capacity, with $\mathcal{U}_t^{\mathrm{out}}$ identifying the UEs left without coverage under the selected activation pattern.

Given the UE association, the signal-to-interference-plus-noise ratio (SINR) of UE $u$ on a PRB of its serving cell $b=b^{\star}(u,t)$ is
\begin{equation}
  \gamma_{u,t}
  =\frac{p_b\,g_{u,b,t}}
        {\displaystyle\sum_{b'\in\mathcal{B}_t^{\mathrm{on}}\setminus\{b\}}
          \min\{\rho_{b',t-1},1\}\,p_{b'}\,g_{u,b',t}+\sigma^{2}},
  \label{eq:sinr}
\end{equation}
where $\sigma^{2}$ is the noise power per PRB and $\rho_{b',t-1}$ is the normalized PRB demand of cell $b'$ in the preceding slot, defined in \eqref{eq:load} below. The factor $\min\{\rho_{b',t-1},1\}$ approximates the fraction of PRBs used by cell $b'$, accounting for reduced interference from lightly loaded cells. The corresponding achievable rate per PRB is $r_{u,t}=W_{\mathrm{PRB}}\log_{2}(1+\gamma_{u,t})$, where $W_{\mathrm{PRB}}$ is the PRB bandwidth.

For a traffic demand of $d_u$ bit/s, UE $u$ requires $n_{u,t}=d_u/r_{u,t}$ PRBs. The demand varies over time to reflect diurnal traffic patterns, with its time index omitted for notational simplicity; the traffic profile is specified in Section~\ref{sec:evaluation}. The normalized load of cell $b$ is the ratio of the aggregate PRB demand of its served UEs to its $N_b$ available PRBs:
\begin{equation}
  \rho_{b,t}
  =\frac{1}{N_b}\sum_{u\in\mathcal{U}_{b,t}}n_{u,t},
  \label{eq:load}
\end{equation}
where $\rho_{b,t}>1$ indicates that demand exceeds the available resources. Values above unity are retained to quantify the degree of overload in the service metrics of Section~\ref{subsec:metrics}. Each cell allocates at most $N_b$ PRBs. When $\rho_{b,t}>1$, the available PRBs are allocated among its served UEs in proportion to their PRB demands. The resulting delivered rate is
\begin{equation}
  R_{u,t}=\frac{d_u}{\max\{\rho_{b,t},1\}},
  \qquad b=b^{\star}(u,t).
  \label{eq:delivered}
\end{equation} Cell deactivation reduces interference but may increase resource demand as users reassociate with cells offering weaker links; CIO control influences this reassociation.

\subsection{Performance Metrics}
\label{subsec:metrics}

The metrics below depend on $(\mathbf s_t,\boldsymbol\theta_t)$ through association and resource demand.

We model network power consumption using the standard affine power model~\cite{auer2011energy}, in which an active cell's power consumption consists of a load-independent component and a load-proportional component. We additionally account for the cost of state transitions:
\begin{align}
  E_t=\sum_{b\in\mathcal{B}}\Bigl[
    &s_{b,t}\bigl(P^{\mathrm{fix}}_b
      +\Delta_b\min\{\rho_{b,t},1\}P^{\mathrm{tx}}_b\bigr)\nonumber\\
    &+(1-s_{b,t})P^{\mathrm{sleep}}_b\Bigr]
     +\zeta\sum_{b\in\mathcal{B}}|s_{b,t}-s_{b,t-1}|,
  \label{eq:power}
\end{align}
where $P_b^{\mathrm{fix}}$ is the load-independent active-state power, $P_b^{\mathrm{sleep}}$ is the sleep-state power, $\Delta_b$ is the power-model slope, and $P_b^{\mathrm{tx}}$ is the maximum transmit power. The coefficient $\zeta$ is the transition energy divided by $T_0$. Clipping the load at unity reflects the PRB limit. We normalize consumption as $\bar{E}_t=E_t/\sum_{b\in\mathcal{B}}(P_b^{\mathrm{fix}}+\Delta_b P_b^{\mathrm{tx}})$, using the all-active, fully loaded network without transitions as the reference.

To define the handover rate, let $b^-_t(u)$ be the cell that last served UE $u$ before slot $t$, when such a cell exists. The handover set is $\mathcal H_t=\{u\in\mathcal U_t\setminus\mathcal U_t^{\mathrm{out}}:b^-_t(u)\text{ exists},\ b^\star(u,t)\ne b^-_t(u)\}$. It includes reconnection to a different cell after outage but excludes first service and return to the same cell. The rate $H_t=|\mathcal H_t|/U_t$ accounts for signaling overhead and service interruption.

Service degradation is the fraction of UEs that are either in outage or served below a minimum rate:
\begin{equation}
  V_t =\frac{1}{U_t}\left(
     \bigl|\mathcal{U}_t^{\mathrm{out}}\bigr|
     +\!\!\sum_{u\in\mathcal{U}_t\setminus\mathcal{U}_t^{\mathrm{out}}}\!\!
       \mathbf{1}\!\left[R_{u,t}<R_u^{\min}\right]
   \right),
  \label{eq:violation}
\end{equation}
where $R_u^{\min}=\beta d_u$, with $\beta\in(0,1]$. By \eqref{eq:delivered}, a served UE is degraded if and only if its cell load exceeds $1/\beta$. Activation and CIO control jointly affect $V_t$ through coverage, association, and cell loads.

\subsection{Optimization Problem}
\label{subsec:optimization}

The operator minimizes normalized power consumption and handover cost subject to a service degradation limit. We optimize over policies $\mu$ mapping observed histories to $(\mathbf{s}_t,\boldsymbol{\theta}_t)$ without knowledge of future demand or mobility, using long-run averages to evaluate continuous operation:
\begin{subequations}
\label{eq:problem}
\begin{align}
  \min_{\mu}\quad
  &\lim_{T'\to\infty}\frac{1}{T'}\sum_{t=0}^{T'-1}
   \mathbb{E}^{\mu}\bigl[\bar{E}_t+w_{\mathrm{h}}H_t\bigr]
  \label{eq:problem_obj}\\
  \text{s.t.}\quad
  &\lim_{T'\to\infty}\frac{1}{T'}\sum_{t=0}^{T'-1}
   \mathbb{E}^{\mu}\bigl[V_t\bigr]\le V_{\max},
  \label{eq:problem_qos}\\
  &\mathbf{s}_t=\mathbf{s}_{\lfloor t/K\rfloor K},\quad\forall t,
  \label{eq:problem_epoch}\\
  &\sum_{\tau=t-T_{\mathrm{dwell}}+1}^{t}|s_{b,\tau}-s_{b,\tau-1}|\le 1,
   \quad\forall b,\ \forall t,
  \label{eq:problem_dwell}\\
  &\sum_{b'\in\mathcal{N}_b}s_{b',t}\ge 1-s_{b,t},\quad\forall b,\ \forall t,
  \label{eq:problem_cover}\\
  &\mathbf{s}_t\in\{0,1\}^B,\quad\boldsymbol{\theta}_t\in\Theta^B,
   \quad\forall t.
  \label{eq:problem_action}
\end{align}
\end{subequations}
Here, $\mathbb E^\mu$ averages over network evolution and policy randomization, $w_{\mathrm h}$ weights handover cost relative to normalized power consumption, and $V_{\max}$ specifies the service limit. Constraints~\eqref{eq:problem_epoch} and \eqref{eq:problem_dwell} impose the activation interval and dwell time. The active-neighbor condition~\eqref{eq:problem_cover} supports reassociation from sleeping cells; coverage is still determined by received power. The operator implements this coupled control through applications with distinct objectives, time scales, and observations. The following analysis illustrates how myopic application decisions can conflict despite a service-feasible operating point.

\subsection{Myopic Control and Observation Limitations}
\label{subsec:conflict}

We examine a two-cell instance to characterize conflicts under myopic ES--MLB control and the limitations of load observations in predicting the service consequences of deactivation. Each cell has $N$ PRBs. The demands $a_1$ and $a_2$ originate from UEs whose strongest cells are cells 1 and 2, respectively, and are measured in PRBs required at those cells. An additional demand $m$ originates from overlap UEs that can be served by either cell at the same resource cost. All UEs are within coverage of both cells. Serving a native UE through its weaker cell increases its PRB demand by a factor $\chi>1$; this simplified instance neglects the interference reduction from cell deactivation. We assume $a_2+m\le N$ and $|a_1-a_2|\le m$. Cell 1 remains active, while the ES-rApp controls $s_2$.

We represent the effect of CIO control by the overlap demand $y\in[0,m]$ assigned to cell 1, treating this demand as continuously divisible. The remaining overlap demand $m-y$ is assigned to cell 2 when it is active. The resulting loads are
\begin{equation}
  (\rho_1,\rho_2)=
  \begin{cases}
    \Bigl(\dfrac{a_1+y}{N},\;\dfrac{a_2+m-y}{N}\Bigr),
      & s_2=1,\\[10pt]
    \Bigl(\dfrac{a_1+m+\chi a_2}{N},\;0\Bigr),
      & s_2=0.
  \end{cases}
  \label{eq:two_cell_loads}
\end{equation}
With both cells active, their loads are equal at $y^{\star}=(a_2+m-a_1)/2\in[0,m]$, yielding the balanced load $\bar\rho=(a_1+a_2+m)/(2N)$. With cell 2 inactive, the load of cell 1 is $\rho^{\mathrm{off}}=(a_1+m+\chi a_2)/N$. Since no UE is in outage, all UEs meet their minimum rates if and only if every active cell has load at most $1/\beta$.

Consider two myopic control rules. The MLB-xApp minimizes the peak load by selecting $y^{\star}$ whenever both cells are active. The ES-rApp deactivates cell 2 when $\rho_2\le\rho_{\mathrm{th}}$ and reactivates it when the remaining cell cannot meet the minimum-rate requirement. Its threshold decision uses the aggregate load without distinguishing native and overlap demand or accounting for the inflation factor $\chi$. We consider ES decision epochs at which switching is permitted by the dwell constraint and the faster MLB controller has balanced the loads whenever both cells are active.

\begin{proposition}[Oscillation under myopic control]
\label{prop:cycle}
If
\begin{subequations}
\label{eq:cycle_cond}
\begin{align}
  \bar\rho
  &\le\rho_{\mathrm{th}}<\frac{a_2+m}{N},
  \label{eq:cycle_cond_a}\\
  \rho^{\mathrm{off}}
  &>\frac{1}{\beta},
  \label{eq:cycle_cond_b}
\end{align}
\end{subequations}
then the myopic rules admit no fixed point and alternate between cell 2 being active and inactive at successive eligible ES decision epochs, although $(s_2,y)=(1,y^{\star})$ satisfies every UE's minimum-rate requirement.
\end{proposition}

\begin{IEEEproof}
When both cells are active, the MLB-xApp selects $y^{\star}$, giving $\rho_2=\bar\rho\le\rho_{\mathrm{th}}$. The ES-rApp therefore deactivates cell 2. The resulting load is $\rho^{\mathrm{off}}>1/\beta$, so the ES-rApp reactivates cell 2 at the next eligible decision epoch. Load balancing restores $y^{\star}$, and the sequence repeats. Neither activation state is a fixed point of these updates. Nevertheless, the balanced state satisfies $\bar\rho\le\rho_{\mathrm{th}}<(a_2+m)/N\le1\le1/\beta$ and is therefore feasible.
\end{IEEEproof}

The upper bound in \eqref{eq:cycle_cond_a} ensures that cell 2 remains active in the initial state $y=0$, where $\rho_2=(a_2+m)/N>\rho_{\mathrm{th}}$. Load balancing then lowers $\rho_2$ to $\bar\rho\le\rho_{\mathrm{th}}$, triggering deactivation and initiating the cycle.

To quantify the cycle cost, consider the idealized case in which MLB restores balance immediately after reactivation and ES applies its rule at the first eligible decision epoch after each transition. Let $K_{\mathrm d}=K\lceil T_{\mathrm{dwell}}/K\rceil$, the shortest interval between transitions permitted by both the ES decision schedule and the dwell constraint.

\begin{corollary}[Cost of the myopic cycle]
\label{cor:cost}
Under the conditions of Proposition~\ref{prop:cycle} and the instantaneous-balancing convention above, the activation and load trajectory after the initial transient has period $2K_{\mathrm d}$. Its average degradation, cell-2 transition rate per slot, and average switching power satisfy
\begin{equation}
  \bar V=\frac12,\qquad
  r_{\mathrm{sw}}=\frac{1}{K_{\mathrm d}},\qquad
  \bar P_{\mathrm{sw}}^{\mathrm{avg}}=\frac{\zeta}{K_{\mathrm d}}.
  \label{eq:cycle_cost}
\end{equation}
Thus, the cycle violates every requirement $V_{\max}<1/2$, whereas maintaining the balanced all-active state gives $V_t=0$ and no subsequent switching.
\end{corollary}

\begin{IEEEproof}
At the first eligible epoch after reactivation, balanced loads trigger deactivation. At the first eligible epoch after deactivation, the remaining cell's overload triggers reactivation. Each phase therefore lasts $K_{\mathrm d}$ slots. In the inactive phase, all UEs are covered by cell 1 and its load exceeds $1/\beta$, so $V_t=1$. In the balanced active phase, both loads are at most one and $V_t=0$. Equal phase lengths give $\bar V=1/2$. Two transitions in $2K_{\mathrm d}$ slots give $r_{\mathrm{sw}}=1/K_{\mathrm d}$ and $P_{\mathrm{sw}}^{\mathrm{avg}}=\zeta/K_{\mathrm d}$.
\end{IEEEproof}

Corollary~\ref{cor:cost} separates the effects of dwell time on switching and service. A longer dwell time reduces the average switching power but also prolongs each overloaded interval, leaving the average degradation unchanged in this idealized cycle. Threshold changes within \eqref{eq:cycle_cond_a} likewise leave these averages unchanged. The result quantifies the two-cell mechanism rather than predicting degradation in the multi-cell simulations.

\begin{figure}[t]
\centering
\includegraphics[width=0.95\linewidth]{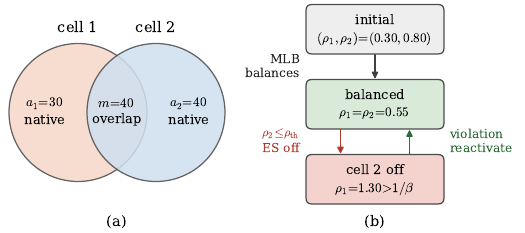}
\caption{Two-cell conflict: native and overlap UE groups (left), and alternating balanced and deactivated states under myopic control (right).}
\label{fig:instance}
\end{figure}

For example (Fig.~\ref{fig:instance}), let $N=100$, $a_1=30$, $a_2=40$, $m=40$, $\chi=1.5$, $\beta=0.8$, and $\rho_{\mathrm{th}}=0.6$. Balancing changes the loads from $(0.30,0.80)$ to $(0.55,0.55)$, triggering deactivation. Cell 2 then transfers $15$ PRBs of overlap demand and native demand requiring $60$ PRBs on cell 1, raising its load to $1.30>1/\beta=1.25$. Every UE therefore receives its full demand at the balanced point but only approximately $77\%$ of its demand with cell 2 inactive. Corollary~\ref{cor:cost} gives $\bar V=0.5$ despite the service-feasible balanced point.

Lowering $\rho_{\mathrm{th}}$ can prevent this particular cycle. However, the loads observed while both cells are active do not reveal the transfer cost $\chi$, which determines the service outcome after deactivation. The following result formalizes this ambiguity for a common policy applied to two instances.

\begin{proposition}[Indistinguishable observations and different service outcomes]
\label{prop:indist}
Consider two static instances $\mathcal I$ and $\mathcal I'$ of the two-cell model. They share $(N,a_1,a_2,m,\beta)$, UE traffic demands, resource costs while both cells are active, initial observation histories and dwell timers, and the same deterministic MLB rule. They differ only in the native-demand transfer factors $\chi>\chi'>1$, with
\begin{equation}
  \frac{a_1+m+\chi'a_2}{N}\le\frac1\beta
  <\frac{a_1+m+\chi a_2}{N}.
  \label{eq:indist_cond}
\end{equation}
Starting with both cells active, a common deterministic ES policy whose observations consist of cell loads, demand histories, activation states, and dwell timers receives identical observations in the two instances until its first deactivation of cell 2. It therefore either keeps cell 2 active in both instances or first deactivates it at the same epoch in both. In the latter case, every UE meets its minimum rate in $\mathcal I'$ while cell 2 is inactive, whereas $V_t=1$ in $\mathcal I$ for at least $K_{\mathrm d}$ consecutive slots.
\end{proposition}

\begin{IEEEproof}
While both cells are active, \eqref{eq:two_cell_loads} does not depend on $\chi$. The common traffic demands, active-state resource costs, and MLB rule therefore generate the same loads and demand histories. Starting from identical histories, a common deterministic ES policy selects identical actions; as long as it leaves cell 2 active, the activation states and dwell timers also remain identical. Induction gives identical observations and decisions up to the first deactivation. If deactivation occurs, \eqref{eq:indist_cond} places the two resulting cell-1 loads on opposite sides of $1/\beta$. All UEs remain covered, so \eqref{eq:delivered} gives the stated service outcomes. The dwell constraint and epoch schedule prevent reactivation for at least $K_{\mathrm d}$ slots.
\end{IEEEproof}

In the preceding example, $\chi'=1.3$ gives an inactive-state load of $1.22\le1.25$, despite identical all-active observations. Proposition~\ref{prop:indist} establishes an ambiguity under the ES observation model in \eqref{eq:obs_es}, which excludes per-UE link measurements. Randomization does not resolve this ambiguity: identical histories yield the same distribution of first-deactivation decisions. The result concerns immediate service outcomes, and a finite degraded interval need not violate the long-run average constraint. Policies trained in different environments can nevertheless differ because their parameters encode different interaction experience. These findings motivate a formulation that explicitly captures the applications' coupled actions and their service consequences while preserving their distinct objectives. Section~\ref{sec:game} develops this formulation as an asymmetrically constrained Markov game.

\section{Markov Game Formulation}
\label{sec:game}

We formulate ES--MLB coexistence by retaining each application's objective and coupling their decisions through a service requirement. MLB penalizes service degradation and handovers, whereas ES minimizes energy consumption subject to the service constraint. This asymmetric structure guides the design of ACCORD's learning architecture.

The resulting asymmetrically constrained Markov game is defined as $\mathcal G=\langle\mathcal N,\mathcal S,\{\mathcal A^i\},\{\Omega^i\},P,\{R^i\},C,\{\gamma_i\}\rangle$. Here, $\mathcal N=\{\mathrm E,\mathrm M\}$ denotes ES and MLB, $\mathcal S$ is the environment state space, $\mathcal A^i$ and $\Omega^i$ are agent $i$'s action space and observation function, $P$ is the network transition kernel, $R^i$ is its reward, and $C$ is the service-constraint functional evaluated under the joint policy and imposed on ES. Discount factors $\gamma_{\mathrm M}=\gamma$ and $\gamma_{\mathrm E}$ apply to slot-level and epoch-level returns, respectively.

\subsection{State, Observations, and Actions}
\label{subsec:state}

At the beginning of slot $t$, the controllers use measurements and configurations from slot $t-1$. We define the global state available for control as
\begin{equation*}
  \mathbf{x}_t=\bigl(\{\rho_{b,t-1}\}_{b\in\mathcal{B}},\mathbf{s}_{t-1},
  \boldsymbol{\theta}_{t-1},\{\mathbf{D}_{b,t-1}\}_{b\in\mathcal{B}},
  \boldsymbol{\tau}_{t-1}\bigr)\in\mathcal{S}.
\end{equation*}
This controller-accessible state contains measurements, applied configurations, and recent history. The underlying Markov environment also contains UE positions, channels, demands, and diurnal phase. Neither agent observes $\mathbf x_t$ in full; actions determine slot-$t$ association, loads, rewards, and timer updates.

\noindent\textit{Demand history:}
The aggregate demand associated with cell $b$ in slot $t$ is $D_{b,t}=\sum_{u\in\mathcal{U}_{b,t}}d_u$. At the beginning of slot $t$, the available demand window is $\mathbf{D}_{b,t-1}=[D_{b,t-1},\dots,D_{b,t-W}]$, containing the $W$ most recent measurements. This window provides temporal context for control decisions, particularly the ES action that remains fixed for $K$ slots.

\noindent\textit{Dwell timer:}
For each cell $b$, the dwell timer records the number of slots elapsed since its last activation-state transition, capped at $T_{\mathrm{dwell}}$. After applying the activation vector in slot $t$, it is updated as
\begin{equation}
  \tau_{b,t}=
  \begin{cases}
    0, & s_{b,t}\neq s_{b,t-1},\\[2pt]
    \min\{\tau_{b,t-1}+1,\;T_{\mathrm{dwell}}\}, & \text{otherwise},
  \end{cases}
  \label{eq:dwell_timer}
\end{equation}
with $\boldsymbol{\tau}_t=[\tau_{1,t},\dots,\tau_{B,t}]^{\!\top}$. The ES agent observes $\boldsymbol{\tau}_{t-1}$ before selecting the activation vector for slot $t$. Cell $b$ may change state only if $\tau_{b,t-1}\ge T_{\mathrm{dwell}}-1$, which implements the dwell constraint \eqref{eq:problem_dwell}. We initialize $\tau_{b,-1}=T_{\mathrm{dwell}}$, consistent with the initially all-active network and the absence of prior transitions. The timers summarize the switching history needed to determine activation feasibility.

\noindent\textit{Observations:}
Each agent observes the cluster measurements and its own control configuration, but not the configuration set by the other:
\begin{align}
  \mathbf{o}^{\mathrm{E}}_t &= \Omega^{\mathrm{E}}(\mathbf{x}_t)
    = \bigl(\{\rho_{b,t-1}\}_{b\in\mathcal{B}},\;\mathbf{s}_{t-1},\;
      \{\mathbf{D}_{b,t-1}\}_{b\in\mathcal{B}},\;\boldsymbol{\tau}_{t-1}\bigr),
    \label{eq:obs_es}\\
  \mathbf{o}^{\mathrm{M}}_t &= \Omega^{\mathrm{M}}(\mathbf{x}_t)
    = \bigl(\{\rho_{b,t-1}\}_{b\in\mathcal{B}},\;
      \boldsymbol{\theta}_{t-1},\;
      \{\mathbf{D}_{b,t-1}\}_{b\in\mathcal{B}}\bigr).
    \label{eq:obs_mlb}
\end{align}
Both controllers receive cell measurements, through O1 for Non-RT and E2 for Near-RT control. Each maintains its own configuration. Loads convey the other's effects: inactive cells carry no load, and CIO adjustments redistribute users. Thus, policies observe interaction outcomes without exchanging control parameters.

\begin{remark}[Information conveyed by aggregate loads]
\label{rem:observability}
For positive UE demands and finite positive serving rates, $\rho_{b,t}>0$ implies $s_{b,t}=1$, since UEs associate only with active cells. Conversely, an active cell serving at least one UE has positive load. Hence, the estimator $\hat s_{b,t}=\mathbf{1}[\rho_{b,t}>0]$ misclassifies an activation state only when an active cell serves no UEs. Since the MLB observation at slot $t$ contains loads from slot $t-1$, this inference concerns the preceding activation vector. Moreover, for fixed $\mathbf s_t$ and $\mathbf s_{t-1}$, CIOs affect instantaneous power consumption in \eqref{eq:power} only through the resulting loads. These properties provide a basis for decentralized learning: aggregate loads convey part of the other application's control effects, while interaction during training provides experience of the resulting service outcomes. Each agent can use its own observations and learning signals to learn responses to these effects without directly observing the other application's control configuration. Unlike inference from pre-deactivation observations alone in Proposition~\ref{prop:indist}, training also incorporates experience of post-deactivation outcomes into the policy and critics. This motivates agent-specific policies and critics; Section~\ref{subsec:ablations} evaluates the benefit of additionally supplying CIOs to ES and activation states and dwell timers to MLB.
\end{remark}

\noindent\textit{Actions:}
The action spaces are
\begin{equation}
  \mathcal{A}^{\mathrm{E}}=\{0,1\}^{B},
  \qquad
  \mathcal{A}^{\mathrm{M}}=\{-\delta,\,0,\,+\delta\}^{B}.
  \label{eq:actions}
\end{equation}
The ES action specifies the cell activation vector, while the MLB action adjusts each CIO by one quantization step:
\begin{equation}
  \boldsymbol{\theta}_t=\mathrm{clip}\bigl(
    \boldsymbol{\theta}_{t-1}+\mathbf{a}^{\mathrm{M}}_t\bigr),
  \label{eq:cio_update}
\end{equation}
where clipping is applied componentwise to $[\theta_{\min},\theta_{\max}]$. A zero action preserves the current offset. Including $\boldsymbol{\theta}_{t-1}$ in the MLB observation allows the agent to select each adjustment with knowledge of the current CIO configuration.

The MLB agent acts every slot, while the ES agent acts once every $K$ slots, as specified in \eqref{eq:problem_epoch}. Let $\mathcal{T}_k=\{kK,\dots,(k+1)K-1\}$ denote the slots of epoch $k$. At its start, the ES agent receives $\mathbf{o}^{\mathrm{E}}_{kK}$, abbreviated as $\mathbf{o}^{\mathrm{E}}_k$, containing measurements and configurations through slot $kK-1$. Its applied activation vector $\mathbf{s}^{(k)}$ is held fixed over $\mathcal{T}_k$ and must satisfy the dwell constraint \eqref{eq:problem_dwell} and the active-neighbor condition \eqref{eq:problem_cover}. In each slot, the applicable activation vector and updated CIO vector are applied before evaluating the association rule \eqref{eq:association}. The resulting measurements and updated timers then form the observations for the next slot.

\subsection{Rewards and Asymmetric Service Coupling}
\label{subsec:design}
\label{subsec:rewards}

We distribute the objective terms and constraint of \eqref{eq:problem} according to the applications' control roles. MLB directly penalizes service degradation and handover cost through $R^{\mathrm{M}}_t=-V_t-w_{\mathrm{h}}H_t$. ES minimizes energy consumption through the epoch-level reward $R^{\mathrm{E}}_k=-\frac{1}{K}\sum_{t\in\mathcal{T}_k}\bar E_t$, which accounts for the MLB response throughout the activation interval and the switching cost included in $E_t$. For the joint policy $\pi=(\pi^{\mathrm{E}},\pi^{\mathrm{M}})$, service is constrained by
\begin{equation}
 C(\pi)=\lim_{T'\to\infty}\frac{1}{T'}\sum_{t=0}^{T'-1}\mathbb{E}^{\pi}[V_t]\le V_{\max}.\label{eq:constraint}
\end{equation}
A Lagrange multiplier enforces the constraint in ES alone. MLB directly penalizes degradation; applying the multiplier to MLB would change its service--handover trade-off. This assignment lets ES adjust deactivation to the service relief supplied by MLB while preserving separate objectives. The policies remain coupled: CIOs affect load-dependent energy, and deactivation induces handovers. A game equilibrium therefore need not minimize \eqref{eq:problem}; Section~\ref{sec:evaluation} compares the learned policies with centralized control.

\subsection{Solution Concept}
\label{subsec:solution}

We characterize the desired interaction by an equilibrium that preserves the agents' distinct objectives and reflects the asymmetric service constraint. Let $\Pi^{\mathrm E}$ and $\Pi^{\mathrm M}$ denote the policy spaces under the specified observations and admissible actions. For ES, admissibility is defined for the executed activation decisions, which satisfy the update schedule, dwell-time constraint, and active-neighbor condition in \eqref{eq:problem_epoch}--\eqref{eq:problem_cover}. Define $\Pi^{\mathrm E}_{\mathrm{feas}}(\pi^{\mathrm M})=\{\pi^{\mathrm E}\in\Pi^{\mathrm E}:C(\pi^{\mathrm E},\pi^{\mathrm M})\le V_{\max}\}$. A joint policy $\pi^\star=(\pi^{\mathrm E\star},\pi^{\mathrm M\star})$ is an equilibrium if $C(\pi^\star)\le V_{\max}$ and
\begin{equation}
\begin{aligned}
J^{\mathrm E}(\pi^\star)
&\ge J^{\mathrm E}(\pi^{\mathrm E},\pi^{\mathrm M\star}),
&&\forall\pi^{\mathrm E}\in\Pi^{\mathrm E}_{\mathrm{feas}}(\pi^{\mathrm M\star}),\\
J^{\mathrm M}(\pi^\star)
&\ge J^{\mathrm M}(\pi^{\mathrm E\star},\pi^{\mathrm M}),
&&\forall\pi^{\mathrm M}\in\Pi^{\mathrm M}.
\end{aligned}
\label{eq:equilibrium}
\end{equation}
ES therefore admits only service-feasible deviations, whereas MLB considers all admissible deviations. The dependence of the ES feasible set on the MLB policy gives the generalized Nash structure~\cite{facchinei2010gne}. The agent-specific returns are
\begin{equation*}
J^{\mathrm M}(\pi)=\mathbb E^\pi\!\left[\sum_{t=0}^{\infty}\gamma^tR^{\mathrm M}_t\right],
\quad
J^{\mathrm E}(\pi)=\mathbb E^\pi\!\left[\sum_{k=0}^{\infty}\gamma_{\mathrm E}^kR^{\mathrm E}_k\right].
\end{equation*}
The epoch discount $\gamma_{\mathrm E}$ is selected independently of $\gamma$, rather than fixed to $\gamma^K$, to set the ES learning horizon. This asymmetric best-response structure guides ACCORD's updates: a multiplier incorporates the service constraint into ES learning, while MLB optimizes its service and handover return without an additional service-feasibility restriction. An equilibrium satisfying \eqref{eq:equilibrium} is service-feasible by definition, but convergence of ACCORD to such an equilibrium is not guaranteed. The service feasibility of the learned policies is evaluated in Section~\ref{sec:evaluation}.

\section{The ACCORD Algorithm}
\label{sec:algorithm}

ACCORD implements the asymmetric learning structure of Section~\ref{sec:game} using agent-specific critics and a service-constraint multiplier applied only to the ES update. Each agent estimates its own return from its own observation and acts at its respective control time scale. Unlike cooperative MAPPO with shared rewards and centralized value estimation~\cite{yu2022surprising}, ACCORD retains separate objectives and decentralized critics. Section~\ref{subsec:ablations} evaluates the benefit of providing the critics with additional control-configuration information.

\subsection{Neural Networks}
\label{subsec:networks}

\begin{figure}[t]
\centering
\includegraphics[width=\linewidth]{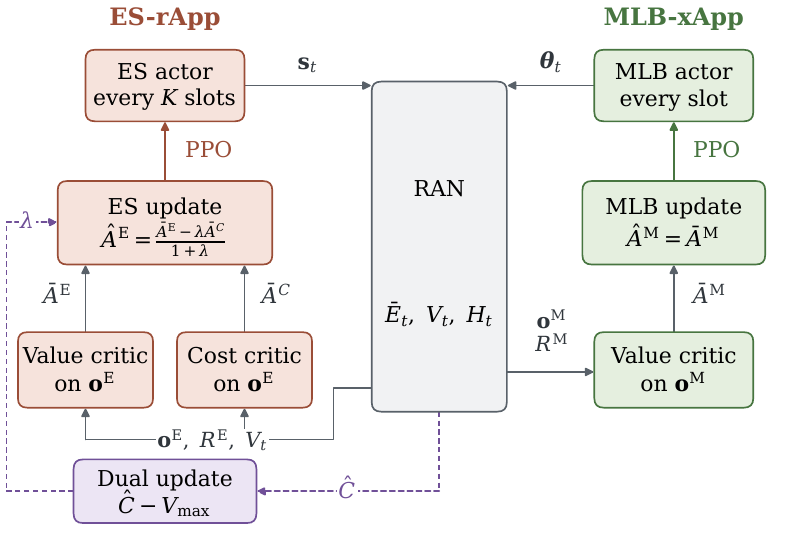}
\caption{ACCORD training architecture. Each agent uses its own observation and value critic, while ES additionally uses a service-cost critic. The multiplier $\lambda$, updated from smoothed degradation $\hat C$, weights the cost advantage only in the ES actor update~\eqref{eq:penalized_adv}; MLB uses its own reward advantage. Only the actors are deployed, with ES acting every $K$ slots and MLB every slot.}
\label{fig:accord}
\end{figure}

ACCORD trains five networks (Fig.~\ref{fig:accord}): an actor and a value critic for each agent, and a separate cost critic for the service constraint. All networks are multilayer perceptrons. Only the actors are required at deployment, together with the action masking and projection described below.

\noindent\textit{ES actor:}
To avoid an output space that grows exponentially with the number of cells, the ES policy is factorized across cells. The actor, parameterized by $\phi_{\mathrm{E}}$, maps $\mathbf{o}^{\mathrm{E}}_k$ to $B$ activation logits $\boldsymbol{\ell}(\mathbf{o}^{\mathrm{E}}_k;\phi_{\mathrm{E}})\in\mathbb{R}^{B}$. A dwell mask fixes each ineligible cell to its current activation state, giving the activation probability
\begin{equation}
  p_b^{\mathrm{E}}=
  \begin{cases}
    \sigma\bigl(\ell_b(\mathbf{o}^{\mathrm{E}}_k;\phi_{\mathrm{E}})\bigr),
      & \tau_{b,kK-1}\ge T_{\mathrm{dwell}}-1,\\[3pt]
    s_{b,kK-1},
      & \text{otherwise},
  \end{cases}
  \label{eq:mask}
\end{equation}
where $\sigma$ is the logistic function and $\tau_{b,kK-1}$ is the dwell timer at the end of the preceding epoch. The ES policy is
\begin{equation}
  \pi^{\mathrm{E}}_{\phi_{\mathrm{E}}}
    \bigl(\mathbf{s}\mid\mathbf{o}^{\mathrm{E}}_k\bigr)
  =\prod_{b\in\mathcal{B}}
    \mathrm{Bern}\bigl(s_b;\,p_b^{\mathrm{E}}\bigr).
  \label{eq:policy_e}
\end{equation}
Every sampled action therefore satisfies the dwell constraint \eqref{eq:dwell}. The active-neighbor condition \eqref{eq:problem_cover} couples cells and is enforced by projection after sampling. Starting from the current feasible activation vector, eligible requested activations are applied first. Requested deactivations are then examined in increasing order of cell load, and a deactivation is withheld if it would leave any sleeping cell without an active neighbor. This projection is treated as part of the environment: the rollout buffer stores the sampled activation vector and its log-probability, while the network applies the projected vector.

\noindent\textit{MLB actor:}
The MLB actor, parameterized by $\phi_{\mathrm{M}}$, maps $\mathbf{o}^{\mathrm{M}}_t$ to a logit matrix $\mathbf{Z}(\mathbf{o}^{\mathrm{M}}_t;\phi_{\mathrm{M}})\in\mathbb{R}^{B\times3}$. Each row $\mathbf{z}_b$ scores the three CIO adjustments $\{-\delta,0,+\delta\}$ for cell $b$. With $\mathbf{q}_b=\mathrm{softmax}(\mathbf{z}_b)$, the policy is
\begin{equation}
  \pi^{\mathrm{M}}_{\phi_{\mathrm{M}}}
    \bigl(\mathbf{a}^{\mathrm{M}}\mid\mathbf{o}^{\mathrm{M}}_t\bigr)
  =\prod_{b\in\mathcal{B}}
    \mathrm{Cat}\bigl(a^{\mathrm{M}}_b;\,\mathbf{q}_b\bigr).
  \label{eq:policy_m}
\end{equation}
The factorization requires $B$ ES logits and $3B$ MLB logits instead of $2^B$ and $3^B$. Each probability depends on the cluster observation through shared hidden layers, while the sampled actions are conditionally independent across cells before projection.

\noindent\textit{Critics:} The value critics $V^{\mathrm{E}}_{\psi_{\mathrm{E}}}(\mathbf{o}^{\mathrm{E}}_k)$ and $V^{\mathrm{M}}_{\psi_{\mathrm{M}}}(\mathbf{o}^{\mathrm{M}}_t)$ estimate each agent's reward return at its own time scale. A separate cost critic $V^C_{\psi_C}(\mathbf{o}^{\mathrm{E}}_t)$ estimates discounted service degradation every slot, using preceding-slot measurements even within an ES epoch. Its advantages are averaged over the epoch. Keeping the cost critic separate avoids including the changing multiplier explicitly in the critic targets; the multiplier enters only when the ES reward and cost advantages are combined. No network receives the other application's control parameters.

Proposition~\ref{prop:feasibility} establishes that the executed actions satisfy the dwell-time and active-neighbor constraints after applying the mask in \eqref{eq:mask} and the sequential projection described above, regardless of the neural network outputs.

\begin{proposition}[Preservation of activation constraints]
\label{prop:feasibility}
Given an initial activation vector and switching history satisfying \eqref{eq:problem_cover} and \eqref{eq:dwell}, respectively, the dwell mask in \eqref{eq:mask} and the activation-first sequential projection described above preserve both constraints at all subsequent slots, regardless of the actor outputs or MLB actions.
\end{proposition}
\begin{IEEEproof}
By the timer update and mask, a cell can transition only if at least $T_{\mathrm{dwell}}$ slots have elapsed since its previous transition. Rejecting a requested deactivation introduces no additional transition, so the dwell constraint is preserved. Starting from a vector satisfying \eqref{eq:problem_cover}, activating a cell cannot reduce any sleeping cell's number of active neighbors and removes the activated cell's own neighbor requirement. Each subsequent accepted deactivation preserves \eqref{eq:problem_cover} by its acceptance test, while rejection leaves the vector unchanged. Induction over the candidate deactivations and then over ES epochs proves both claims. MLB actions do not change activation states.
\end{IEEEproof}

\subsection{Rollout and Advantage Estimation}
\label{subsec:rollout}

A rollout contains $L$ slots with $K\mid L$. MLB and cost buffers contain $L$ transitions, and the ES buffer contains $L/K$. Actor buffers store observations, sampled actions, rollout log-probabilities, rewards, and next observations; the cost buffer stores slot-level ES observations and $V_t$. ES stores the sampled action before projection, while the network applies its projected activation for $K$ slots. Buffers are cleared after each PPO update round.

For each critic $i\in\{\mathrm{M},C,\mathrm{E}\}$, generalized advantage estimation~\cite{schulman2016gae} uses
\begin{align}
 \delta^i_n&=r^i_n+g_i V^i_{\psi_i}(o^i_{n+1})-V^i_{\psi_i}(o^i_n),\label{eq:delta_m}\\
 A^i_n&=\delta^i_n+g_i\lambda_{\mathrm{GAE}}A^i_{n+1},\qquad
 G^i_n=A^i_n+V^i_{\psi_i}(o^i_n).\label{eq:gae_m}
\end{align}
For MLB and cost, $n=t$, $g_i=\gamma$, and $r^i_n=R^{\mathrm{M}}_t$ and $V_t$, respectively; their inputs are $\mathbf{o}^{\mathrm{M}}_t$ and $\mathbf{o}^{\mathrm{E}}_t$. For ES, $n=k$, $g_i=\gamma_{\mathrm{E}}$, $r^i_n=R^{\mathrm{E}}_k$, and the input is the epoch-start $\mathbf{o}^{\mathrm{E}}_k$. The recursions run backward from zero boundary advantages, with final-observation value bootstrapping for the continuing task. The ES update uses the epoch-averaged cost advantage
\begin{equation}
 A^C_k=\frac{1}{K}\sum_{t\in\mathcal T_k}A^C_t,\label{eq:cost_adv_epoch}
\end{equation}
which associates each ES decision with the service costs over its activation interval, including the intervening MLB response.

\subsection{Learning Objectives}
\label{subsec:objectives}

\noindent\textit{Dual update:}
After each rollout, we update a smoothed estimate of service degradation and adjust the multiplier by projected dual ascent~\cite{tessler2019rcpo,ray2019benchmarking}:
\begin{equation}
\begin{aligned}
  \hat C&\leftarrow(1-\kappa)\hat C+
  \frac{\kappa}{N_{\mathrm{env}}L}
  \sum_{e=1}^{N_{\mathrm{env}}}\sum_{t=0}^{L-1}V_{e,t},\\
  \lambda&\leftarrow\mathrm{clip}_{[0,\lambda_{\max}]}
  \bigl(\lambda+\eta_\lambda(\hat C-V_{\max})\bigr),
\end{aligned}
\label{eq:lambda_update}
\end{equation}
where $V_{e,t}$ is the degradation in slot $t$ of environment $e$, $L$ is the rollout length per environment, and $N_{\mathrm{env}}$ is the number of parallel environments. The parameters $\kappa\in(0,1]$, $\eta_\lambda$, and $\lambda_{\max}$ specify the smoothing coefficient, multiplier step size, and multiplier upper bound, respectively. The estimate $\hat C$ is initialized directly to the first rollout's average degradation. Starting from $\lambda_0$, the shared multiplier is updated once per training iteration before the PPO updates.

\noindent\textit{Advantage construction:}
The reward advantages and epoch-averaged cost advantages are normalized separately within their respective buffers, yielding $\bar{A}^{\mathrm{M}}_t$, $\bar{A}^{\mathrm{E}}_k$, and $\bar{A}^{C}_k$. The actor updates use
\begin{equation}
  \hat{A}^{\mathrm{E}}_k
    =\frac{\bar{A}^{\mathrm{E}}_k-\lambda\bar{A}^{C}_k}{1+\lambda},
  \qquad
  \hat{A}^{\mathrm{M}}_t=\bar{A}^{\mathrm{M}}_t.
  \label{eq:penalized_adv}
\end{equation}
Thus, the multiplier adjusts the balance between energy reward and service cost only in the ES update. Dividing by $1+\lambda$ prevents the combined advantage from growing in magnitude solely because the multiplier increases. Following~\cite{yu2022surprising}, value normalization is also applied to the return targets $G^{\mathrm{M}}_t$, $G^C_t$, and $G^{\mathrm{E}}_k$.

\noindent\textit{Critic loss:}
Each critic minimizes the mean squared error between its prediction and return target in the normalized value scale:
\begin{equation}
  \mathcal{L}_{V}(\psi_i)
  =\hat{\mathbb{E}}\Bigl[
    \bigl(\bar{V}^{i}_{\psi_i}(\mathbf{o}^{i})-\bar{G}^{i}\bigr)^2
    \Bigr],
  \qquad i\in\{\mathrm{M},C,\mathrm{E}\},
  \label{eq:critic_loss}
\end{equation}
where bars denote value normalization and $\hat{\mathbb{E}}$ denotes the empirical average over the corresponding buffer. For the cost critic, $\mathbf{o}^{C}$ denotes the slot-level ES observation $\mathbf{o}^{\mathrm{E}}_t$. TD residuals are computed using critic predictions converted back to the original reward or cost scale.

\noindent\textit{Actor loss:}
Each actor minimizes the clipped PPO loss~\cite{schulman2017ppo}
\begin{align}
  \mathcal{L}_{\pi}(\phi_i)
  &=-\hat{\mathbb{E}}\Bigl[
    \min\bigl(\varrho^{i}\hat{A}^{i},\;
      \mathrm{clip}(\varrho^{i},1-\epsilon,1+\epsilon)\hat{A}^{i}\bigr)
    \Bigr]\nonumber\\
  &\quad-\beta_{\mathrm{ent}}\hat{\mathbb{E}}\bigl[
      \mathcal{H}(\pi^{i}_{\phi_i}(\cdot\mid\mathbf{o}^{i}))\bigr],
  \label{eq:ppo}
\end{align}
where $\varrho^i=\pi^i_{\phi_i}(\mathbf a^i\mid\mathbf o^i)/\pi^i_{\mathrm{old}}(\mathbf a^i\mid\mathbf o^i)$, $\epsilon$ is the clipping parameter, and $\beta_{\mathrm{ent}}$ weights the mean per-cell entropy. ES uses the sampled activation before projection. Dwell-masked cells have zero log-probability, entropy, and policy gradient. ES entropy is annealed linearly to zero to reduce persistent exploratory switching; MLB entropy remains fixed. Algorithm~\ref{alg:training} summarizes training. Only the two actors and activation-feasibility processing are required during execution. For fixed demand-history length and hidden-layer width, actor inference scales linearly with the number of cells, with the ES actor evaluated once every $K$ slots and the MLB actor every slot.

\subsection{Deployment in O-RAN}
\label{subsec:deployment}

The operator trains both applications offline in a network simulator that provides their observations and service-degradation measurements $V_t$. Neither vendor needs to disclose its policy, reward, or control configuration to the other. During operation, the actors sample actions from the latest available observations at their respective control intervals. The ES-rApp samples a dwell-masked activation vector, applies the active-neighbor projection, and holds the resulting vector for $K$ slots; the MLB-xApp updates CIOs every slot. Measurements and timers are updated after the controls are applied. Execution retains stochastic action selection and requires only the actors and activation-feasibility processing, without critics or a multiplier. Each actor has approximately $3\times10^4$ parameters and requires $0.04$~ms per action on a single Apple M4 Max CPU thread.

Agents from separate training runs can also be paired without jointly retraining both agents. The ES vendor supplies its actor, critics, multiplier, and training procedure, while the MLB vendor supplies a fixed actor. The operator recalibrates ES with the MLB actor held fixed and selects an ES checkpoint that satisfies the service requirement in validation. The pair is deployed only if such a checkpoint is found. Section~\ref{subsec:separate} evaluates this procedure.

\begin{algorithm}[t]
\caption{ACCORD Training}
\label{alg:training}
\begin{algorithmic}[1]
\Require Rollout length $L$ ($K\mid L$), training parameters in Table~\ref{tab:params}
\State Initialize actors and critics; $\lambda\gets\lambda_0$
\For{each training iteration}
 \State Clear buffers; retain rollout policies $\pi^i_{\mathrm{old}}$
 \For{$t=0,\ldots,L-1$}
  \State Form observations from slot $t-1$
  \If{$t\bmod K=0$}
  \State Sample $\tilde{\mathbf{s}}^{(t/K)}$ from \eqref{eq:policy_e}; project onto \eqref{eq:problem_cover} to obtain $\mathbf{s}^{(t/K)}$
  \EndIf
  \State Sample MLB action and update CIOs by \eqref{eq:cio_update}
  \State Apply both controls; record MLB and cost transitions
  \If{$(t+1)\bmod K=0$}
   \State Record ES transition with the epoch-level ES reward, sampled activation, and its rollout log-probability
  \EndIf
 \EndFor
 \State Compute advantages and targets by \eqref{eq:delta_m}--\eqref{eq:cost_adv_epoch}; initialize or smooth $\hat C$ and update $\lambda$ as described in Section~\ref{subsec:objectives}
 \State Normalize advantages and targets; form \eqref{eq:penalized_adv}
 \For{$e=1,\ldots,N_{\mathrm{PPO}}$}
  \State Update critics and actors over minibatches using \eqref{eq:critic_loss} and \eqref{eq:ppo}
 \EndFor
\EndFor
\end{algorithmic}
\end{algorithm}

\section{Performance Evaluation}
\label{sec:evaluation}

We evaluate whether ACCORD enables energy saving and load balancing to coexist while meeting the service requirement, and examine how the proposed learning architecture contributes to this performance.

\subsection{Simulation Setup}
\label{subsec:setup}

We consider $B=7$ small cells on a hexagonal grid. Large-scale fading uses log-distance path loss and spatially correlated log-normal shadowing; coverage and rates follow Section~\ref{sec:system}. Table~\ref{tab:params} lists network and training parameters.

UEs follow a Gaussian random walk reflected at the cluster boundary. Hotspot UEs start in discs of radius $90$~m around two non-adjacent outer cells. UE $u$ has nominal demand $\bar d$ scaled by the profile of the cell $c(u)$ nearest its initial position:
\begin{align}
  d_{u,t}&=\bar{d}\,\xi_{c(u)}(t),
  \label{eq:diurnal}\\
  \xi_b(t)&=\xi_{\min}+(1-\xi_{\min})\,
    \frac{1+\cos\bigl(2\pi(t-t_{\mathrm{peak},b})/T\bigr)}{2}.
  \nonumber
\end{align}
Here, $T$ is the cycle length, and each episode spans one compressed diurnal cycle. Peak times are randomized each episode, with marginally uniform $t_{\mathrm{peak},b}\in[0,T)$ and hotspot peaks half a cycle apart. Each UE retains its assigned profile as it moves. Demand normalization is fixed during training and retained in evaluation. Unless otherwise specified, $V_{\max}=0.05$ and $\beta=0.8$; we also evaluate service requirements of $V_{\max}=0.03$ and $0.10$.

\begin{table*}[t]
\centering
\caption{Simulation and training parameters}
\label{tab:params}
\footnotesize
\setlength{\tabcolsep}{3pt}
\begin{tabular}{@{}llllll@{}}
\toprule
Cells $B$ & 7 & Inter-site distance & 200 m & Carrier / bandwidth & 3.5 GHz / 20 MHz \\
PRBs $N_b$ / $W_{\mathrm{PRB}}$ & 100 / 180 kHz & Cell Tx power $P^{\mathrm{tx}}_b$ & 30 dBm & Path-loss exponent $n$ & 3.5 \\
Shadowing std. / corr. & 8 dB / 50 m & Noise figure & 7 dB & $\mathrm{RSRP}^{\min}$ & $-120$ dBm \\
UEs $U$ & 100 & Mobility std. & 1 m/slot & Slot $T_0$ / cycle $T$ & 1 s / 3600 slots \\
Demand $\bar{d}$ & 2.2 Mbps & Profile floor $\xi_{\min}$ & 0.2 & Hotspot UE fraction & 0.70 \\
$\beta$ / $V_{\max}$ & 0.8 / 0.05 & Handover weight $w_{\mathrm{h}}$ & 0.1 & CIO range / step & $[-6,6]$ / 1 dB \\
Epoch $K$ / dwell $T_{\mathrm{dwell}}$ & 60 / 300 slots & Demand window $W$ & 10 slots & $P^{\mathrm{fix}}_b$ / $P^{\mathrm{sleep}}_b$ & 30 W / 5 W \\
Load slope $\Delta_b$ & 4.0 & Transition energy $\zeta T_0$ & 20 J &  &  \\
\midrule
Actor / critic LR & $3\!\times\!10^{-4}$ / $10^{-3}$ & $\gamma$ / $\gamma_{\mathrm{E}}$ & 0.99 / 0.98 & $\lambda_{\mathrm{GAE}}$ / clip $\epsilon$ & 0.95 / 0.2 \\
PPO passes $N_{\mathrm{PPO}}$ & 4 & Rollout $L$ & 3600 slots & Parallel envs $N_{\mathrm{env}}$ & 16 \\
Minibatch $M_{\mathrm{M}}$ / $M_{\mathrm{E}}$ & 512 / 64 & Hidden layers & $2\times128$, tanh & Entropy $\beta_{\mathrm{ent}}$ & ES $0.01\!\to\!0$, MLB $0.01$ \\
Smoothing $\kappa$ & 0.1 & $\lambda_0$ / $\eta_\lambda$ & 1 / 0.5 & Multiplier bound $\lambda_{\max}$ & 20 \\
Iterations / seeds & 1000 / 5 & Evaluation episodes & 150 &  &  \\
\bottomrule
\end{tabular}
\end{table*}

\subsection{Baselines}
\label{subsec:baselines}

We compare ACCORD with the following methods using the same $150$ evaluation episodes. All methods satisfy the dwell constraint \eqref{eq:problem_dwell}, the active-neighbor condition \eqref{eq:problem_cover}, and the activation update interval in \eqref{eq:problem_epoch}.

\noindent\textbf{All-on.}
All cells remain active, and all CIOs are fixed at zero. This configuration provides the energy reference used to compute savings.

\noindent\textbf{Rule-based.}
Both applications use load-threshold rules. At each epoch boundary, the ES-rApp deactivates a cell if its load remained below $\rho_{\mathrm{th}}$ throughout the preceding epoch and reactivates a sleeping cell if an active neighbor's load exceeded $\rho_{\mathrm{on}}$ during that epoch. The MLB-xApp decreases $\theta_b$ by $\delta$ when the latest measured load of cell $b$ exceeds the mean load of its active neighbors by more than $\Delta\rho$, and increases it by $\delta$ when it falls below that mean by more than $\Delta\rho$. These adjustments are enabled only when the latest measured load of at least one active cell exceeds $\rho_{\mathrm{trig}}$; otherwise, the offsets are moved toward zero. We set $\rho_{\mathrm{on}}=0.8$, $\rho_{\mathrm{trig}}=0.9$, and $\Delta\rho=0.2$, and sweep $\rho_{\mathrm{th}}$ over $\{0.1,0.2,\dots,0.5\}$. Applying the MLB rule alone with all cells active gives the \emph{All-on + rule MLB} reference.

\noindent\textbf{ES-only learning.}
The ES agent is trained as in ACCORD, while the MLB-xApp follows the fixed rule described above. This baseline represents the approach of learning one control function while retaining a rule-based policy for the other~\cite{bordin2025drl} and isolates the benefit of learning the MLB policy.

\noindent\textbf{Learned ES without MLB.}
The ES agent is trained as in ACCORD, with all CIOs fixed at zero. This baseline measures the energy savings achievable without load balancing.

\noindent\textbf{Centralized.}
A single PPO agent observes the global state and controls both cell activation and CIOs at their respective update intervals. It maximizes the reward $-(\bar{E}_t+w_{\mathrm{h}}H_t)$ subject to the same service constraint. This baseline provides a reference for joint control with access to both applications' configurations, allowing us to assess the performance of ACCORD's decentralized design.

\noindent\textbf{Oracle references.}
We additionally consider two heuristics with access to information beyond the application observations. The \emph{CIO oracle} keeps all cells active and selects offsets by coordinate descent using per-UE channel information, providing a reference for CIO control alone. The \emph{oracle reference} combines this CIO optimization with an activation plan selected using lookahead over the dwell interval and access to future channels and demand, with its load margin swept on a grid with spacing $0.1$. These heuristics provide informed performance references rather than guaranteed upper bounds.

For each $V_{\max}$, the rule-based threshold and oracle load margin are selected independently from their respective grids to maximize energy savings subject to $\bar V\le V_{\max}$ on the same $150$ evaluation episodes. The learned policies are evaluated after a fixed training schedule, without checkpoint selection on these episodes.

\subsection{Evaluation Metrics}
\label{subsec:evaluation}

Each method is evaluated over $150$ independent cycles, with learned policies retaining stochastic action selection. Metrics are averaged over cycles and then, for learned methods, over training seeds. The corresponding $95\%$ confidence intervals are obtained using a two-level bootstrap over seeds and cycles.

Energy saving is $\mathrm{ES}=1-\sum_tE_t/\sum_tE_t^{\mathrm{all\text{-}on}}$, reported as a percentage. We also report average degradation $\bar V$, average handover rate $\bar H$, switching count $\Xi_T=\sum_{t=0}^{T-1}\sum_b|s_{b,t}-s_{b,t-1}|$ with $s_{b,-1}=1$, and reversal ratio $\Xi_{\mathrm{rev}}$, defined as the fraction of deactivations followed by reactivation of the same cell within $T_{\mathrm{dwell}}+K$ slots. Load balance is measured by the time average of Jain's fairness index over active cells:
\begin{equation}
  \mathrm{JFI}_t=\frac{\bigl(\sum_{b\in\mathcal{B}^{\mathrm{on}}_t}\rho_{b,t}\bigr)^2}
  {|\mathcal{B}^{\mathrm{on}}_t|\sum_{b\in\mathcal{B}^{\mathrm{on}}_t}\rho_{b,t}^2}.
  \label{eq:jfi}
\end{equation}
The open-loop degradation $\bar V_{\theta=0}$ is measured by replaying the original activation trajectory with all CIOs fixed at zero. Comparison with $\bar V$ measures the effect of CIO-based reassociation under the same activation decisions.

\begin{table}[t]
\centering
\caption{Performance at $V_{\max}=0.05$ over $150$ cycles. Learned results average five seeds; ES reports mean $\pm$ standard deviation across seeds.}
\label{tab:results}
\scriptsize
\setlength{\tabcolsep}{2.4pt}
\begin{tabular}{@{}lccccccc@{}}
\toprule
Method & ES [\%] & $\bar{V}$ & $\bar{H}$ & $\Xi_T$ & $\Xi_{\mathrm{rev}}$ & JFI & $\bar{V}_{\theta=0}$ \\
\midrule
All-on & 0.0 & .016 & .012 & 0.0 & -- & .654 & -- \\
All-on + rule MLB$^\ddagger$ & $-0.9$ & .026 & .032 & 0.0 & -- & .718 & -- \\
Rule-based$^\ddagger$ & 10.8 & .047 & .040 & 23.2 & 81\% & .819 & -- \\
ES-only learning & $15.5\pm1.8$ & $.069^\ast$ & .039 & 21.3 & 56\% & .831 & .056 \\
Learned ES w/o MLB & $19.6\pm1.5$ & .047 & .011 & 19.8 & 40\% & .768 & -- \\
Centralized & $23.4\pm0.7$ & .041 & .013 & 20.0 & 33\% & .836 & .060 \\
\textbf{ACCORD} & $\mathbf{25.4\pm0.3}$ & .045 & .012 & 19.8 & 32\% & .864 & .073 \\
\midrule
All-on + CIO oracle$^\dagger$ & $-0.5$ & .006 & .013 & 0.0 & -- & .684 & -- \\
Oracle reference$^\dagger$ & 30.7 & .039 & .011 & 21.3 & 28\% & .871 & -- \\
\bottomrule
\end{tabular}

\smallskip
\begin{minipage}{\columnwidth}
\scriptsize
$^\dagger$Oracle reference; not a guaranteed upper bound. $^\ddagger$Uses rule-based MLB. $^\ast$$\bar{V}>V_{\max}$. Boldface marks the largest energy savings among feasible non-oracle methods.
\end{minipage}
\end{table}

\subsection{Comparison with Baselines}
\label{subsec:results}

\begin{figure}[t]
\centering
\includegraphics[width=0.95\linewidth]{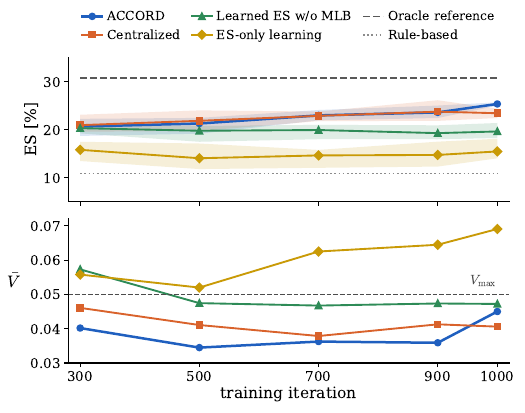}
\caption{Energy savings (top) and service degradation (bottom) at training checkpoints for $V_{\max}=0.05$. Each policy is evaluated over $150$ cycles. Curves show means across five seeds; shading shows the seed range of energy savings.}
\label{fig:checkpoints}
\end{figure}

ACCORD achieves service-feasible coexistence with energy savings comparable to centralized control, using decentralized policies with distinct objectives. As shown in Table~\ref{tab:results}, ACCORD saves $25.4\%$ at $\bar V=0.045$, with a $95\%$ confidence interval of $[0.042,0.048]$, below $V_{\max}=0.05$. Centralized control saves $23.4\%$ at $\bar V=0.041$, with a confidence interval of $[0.037,0.044]$. ACCORD achieves higher energy savings while operating closer to the service limit, so the two methods attain different energy--service operating points. ACCORD's mean degradation remains below the limit at every reported checkpoint, and all five final policies satisfy the requirement (Fig.~\ref{fig:checkpoints}). The multiplier initially increases and subsequently decreases as training progresses.

Learning the MLB policy enables additional energy savings while maintaining service feasibility. Learned ES without MLB saves $19.6\%$ at $\bar V=0.047$, compared with $25.4\%$ at $\bar V=0.045$ for ACCORD, an increase of $5.8$ percentage points in energy savings. Over the last $50$ training iterations, the multiplier averages $2.2\pm0.3$ for ACCORD, $8.3\pm0.5$ without MLB, and $3.6\pm0.5$ for centralized control. The lower multiplier under ACCORD is consistent with learned load redistribution reducing the service penalty required in the ES update.

\begin{figure*}[t]
\centering
\includegraphics[width=0.90\textwidth]{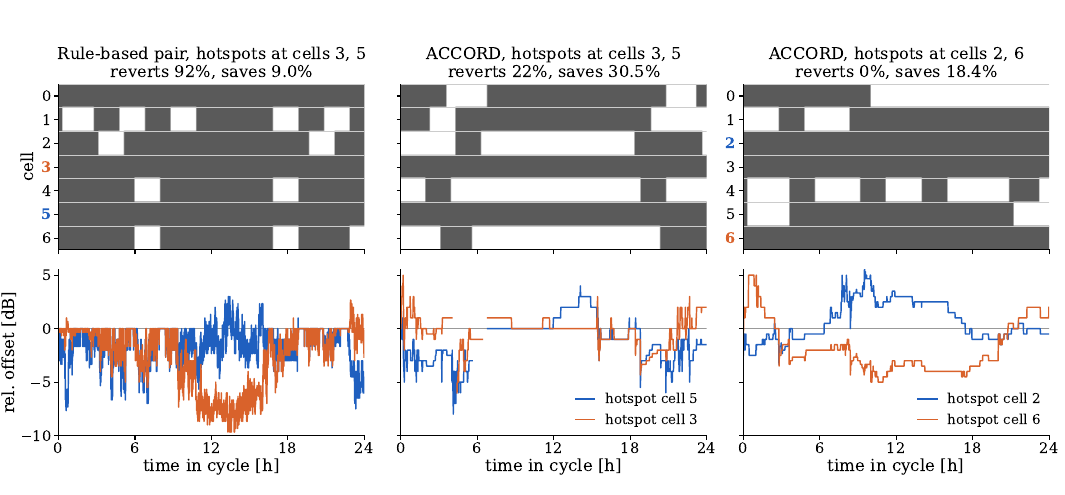}
\caption{Cell activation (top; dark: active, white: sleeping) and hotspot CIOs relative to active neighbors (bottom). Left and middle: rule-based control and ACCORD in the same cycle. Right: the same ACCORD policy in a cycle with different hotspots. Colors identify hotspot cells; curve gaps indicate no active neighbor. Time is mapped to a $24$-hour cycle, and savings are cycle-specific.}
\label{fig:trace}
\end{figure*}

Learned CIO control improves service under ACCORD's activation decisions, whereas rule-based load balancing can worsen service despite improving load balance. Replaying ACCORD's activation trajectory with zero CIOs increases $\bar V$ from $0.045$ to $0.073$, indicating approximately $38\%$ lower degradation with learned CIOs. For ES-only learning, removing rule-based MLB instead lowers degradation from $0.069$ to $0.056$. With all cells active, rule-based MLB increases degradation from $0.016$ to $0.026$ despite improving JFI, whereas the CIO oracle reduces degradation to $0.006$. These results show that equalizing cell loads does not necessarily improve service, consistent with the additional PRB demand caused by reassociation to weaker links. ACCORD achieves this service improvement without increasing the aggregate handover rate relative to All-on. It changes CIOs in $4\%$ of active cell-slots, compared with $36\%$ for rule-based MLB, with CIO-induced handover rates of $0.002$ and $0.028$, respectively. ACCORD retains the All-on aggregate handover rate of $0.012$, whereas the rule-based pair reaches $0.040$. 

Learning both applications also reduces activation reversals associated with ES--MLB conflict. The rule-based pair reverses $81\%$ of deactivations within $T_{\mathrm{dwell}}+K$ slots, consistent with the conflict mechanism in Proposition~\ref{prop:cycle}. ACCORD reduces this ratio to $32\%$, close to the oracle's $28\%$, while reducing switching counts from $23.2$ to $19.8$. Figure~\ref{fig:trace} shows sustained inactive periods under ACCORD, including a cycle with different hotspots. Traces are selected by proximity to aggregate statistics; neither agent observes hotspot labels or cycle phase. In contrast, learning ES alongside fixed rule-based MLB reduces savings from $19.6\%$ to $15.5\%$, raises reversals from $40\%$ to $56\%$, and increases $\bar V$ from $0.047$ to $0.069$ relative to learned ES without MLB. Degradation remains above the requirement despite an increasing multiplier, showing that adapting ES alone does not achieve service-feasible coexistence with this fixed MLB rule in the evaluated setting.

\begin{table}[t]
\centering
\caption{Energy savings and degradation across service requirements over $150$ cycles. Learned results average five seeds; ES reports mean $\pm$ standard deviation across seeds.}
\label{tab:vmax}
\scriptsize
\setlength{\tabcolsep}{1.2pt}
\begin{tabular}{@{}lcccccc@{}}
\toprule
& \multicolumn{2}{c}{$V_{\max}=0.03$} & \multicolumn{2}{c}{$V_{\max}=0.05$} & \multicolumn{2}{c}{$V_{\max}=0.10$} \\
\cmidrule(lr){2-3}\cmidrule(lr){4-5}\cmidrule(l){6-7}
Method & ES [\%] & $\bar{V}$ & ES [\%] & $\bar{V}$ & ES [\%] & $\bar{V}$ \\
\midrule
Rule-based & 3.6 & .027 & 10.8 & .047 & 13.3 & .077 \\
ES-only learning & $15.7\pm2.5$ & $.067^\ast$ & $15.5\pm1.8$ & $.069^\ast$ & $25.3\pm1.0$ & .098 \\
Learned ES w/o MLB & $19.0\pm2.4$ & $.046^\ast$ & $19.6\pm1.5$ & .047 & $27.6\pm1.5$ & .088 \\
\textbf{ACCORD} & $\mathbf{21.1\pm1.3}$ & $.031^\ast$ & $\mathbf{25.4\pm0.3}$ & .045 & $\mathbf{32.0\pm1.6}$ & $.101^{\ast\S}$ \\
\midrule
Oracle reference$^\dagger$ & 28.3 & .020 & 30.7 & .039 & 33.8 & .089 \\
\bottomrule
\end{tabular}

\smallskip
\begin{minipage}{\columnwidth}
\scriptsize
$^\ast$$\bar{V}>V_{\max}$. Boldface marks the largest non-oracle energy savings, irrespective of feasibility. $^\dagger$Oracle reference; not a guaranteed upper bound. $^\S$One seed has $\bar{V}=0.149$; the other four average $0.089$.
\end{minipage}
\end{table}

Service feasibility varies with the target and training seed, even with learned MLB. At $V_{\max}=0.03$, ACCORD saves $21.1\%$ with $\bar V=0.031$ and a $95\%$ confidence interval of $[0.027,0.035]$, compared with degradation of $0.046$ for learned ES without MLB and $0.067$ for ES-only learning (Table~\ref{tab:vmax}). ACCORD therefore reduces degradation substantially, although its mean remains slightly above the limit. At $V_{\max}=0.10$, ACCORD saves $32.0\%$ at $\bar V=0.101$: one seed reaches $0.149$, while the other four average $0.089$. 

\begin{figure}[t]
\centering
\includegraphics[width=0.98\linewidth]{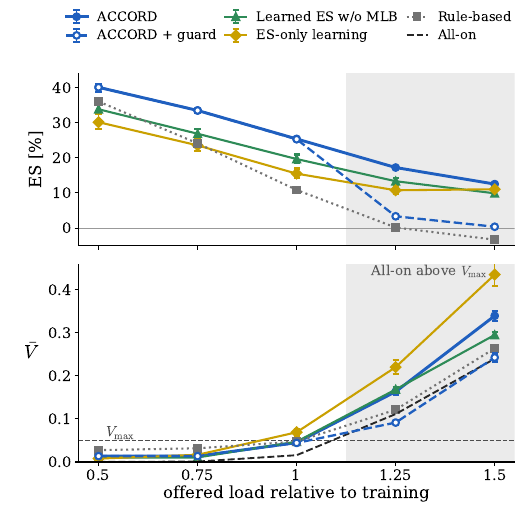}
\caption{Energy savings (top) and service degradation (bottom) under load variation through UE count, without retraining. Each setting uses $150$ evaluation cycles; error bars show $95\%$ confidence intervals for learned methods. Shading marks loads where All-on exceeds $V_{\max}$. ACCORD + guard applies the overload guard described in the text.}
\label{fig:load}
\end{figure}

ACCORD maintains service-feasible energy savings at lighter loads, but the tested methods fail to meet the service requirement under overload. At $0.5$ and $0.75$ times the training load, ACCORD satisfies the requirement and saves $4$--$7$ percentage points more than the best baseline (Fig.~\ref{fig:load}). These conditions overlap with the lighter demand encountered during diurnal training, and degradation near $0.014$ leaves additional service margin. At $1.25$ and $1.5$ times the training load, all methods, including All-on, exceed the limit. ACCORD retains the highest energy savings, although at the highest load its degradation exceeds that of learned ES without MLB.

A traffic-based overload guard reduces energy savings to limit additional service degradation, but does not restore the service target under overload. The guard suspends deactivation when traffic exceeds the $99$th percentile of the training traffic distribution, leaving nominal and lighter-load savings unchanged. At $1.25$ times the training load, guarded ACCORD achieves $\bar V=0.092$, compared with $0.111$ for All-on; at $1.5$ times, the corresponding values are $0.243$ and $0.240$. Thresholds based on the $95$th percentile or maximum training traffic yield similar results.

\begin{table}[t]
\centering
\caption{Cross-seed pairing before and after recalibration and validation at $V_{\max}=0.05$, averaged across pairs with $150$ cycles per pair.}
\label{tab:swap}
\scriptsize
\setlength{\tabcolsep}{3pt}
\begin{tabular}{@{}lcccccc@{}}
\toprule
 & \multicolumn{3}{c}{Before recalibration} & \multicolumn{3}{c}{After Algorithm~\ref{alg:deploy}} \\
\cmidrule(lr){2-4}\cmidrule(l){5-7}
ES--MLB pairs & ES [\%] & $\bar{V}$ & Feasible & ES [\%] & $\bar{V}$ & Feasible \\
\midrule
Same seed ($5$) & 25.4 & .045 & 5/5 & -- & -- & -- \\
Different seeds ($20$) & 25.4 & .046 & 15/20 & 26.0 & .045 & 20/20 \\
\quad Initially exceeding $V_{\max}$ ($5$) & 26.4 & .054 & 0/5 & 25.8 & .046 & 5/5 \\
\quad Initially meeting $V_{\max}$ ($15$) & 25.1 & .044 & 15/15 & 26.0 & .045 & 15/15 \\
\bottomrule
\end{tabular}

\smallskip
\begin{minipage}{\columnwidth}
\scriptsize
Feasible: pairs satisfying $\bar{V}\le V_{\max}$. Subgroups are defined before recalibration. Same-seed actors were trained together; different-seed actors were not.
\end{minipage}
\end{table}

\subsection{Separately Developed Applications}
\label{subsec:separate}

Pairing agents from separate training runs preserves average energy savings but can compromise service feasibility. We pair each ES actor with the other four seeds' MLB actors, yielding $20$ pairs never trained together (Table~\ref{tab:swap}). Without recalibration, savings change by $+0.07$ percentage points, with a $95\%$ confidence interval of $[-0.19,0.33]$, but only $15/20$ pairs satisfy the service limit. The largest $\bar V$ is $0.058$, and four of the five violations involve the same MLB actor.

To adapt ES to its new MLB partner, Algorithm~\ref{alg:deploy} recalibrates ES with MLB fixed for $200$ iterations, one fifth of the original training budget. The delivered ES actor and checkpoints at iterations $100$ and $200$ are evaluated on $150$ validation cycles disjoint from training and final evaluation. The candidate with the highest energy savings among those satisfying the service requirement in validation is selected. Neither application receives the other's policy parameters or control configuration.

Recalibration with validation yields service-feasible operation for all $20$ pairs in final evaluation. Mean savings increase from $25.4\%$ to $26.0\%$, and the across-pair standard deviation of $\bar V$ falls to $0.0027$. The initially infeasible pairs reduce degradation by $0.0025$--$0.014$ while matching or exceeding the savings of their MLB actor's original training pair. Using only the final checkpoint leaves $4/20$ pairs above the limit, demonstrating that checkpoint validation is important in addition to ES recalibration.

\begin{algorithm}[t]
\caption{Recalibration and Deployment}
\label{alg:deploy}
\begin{algorithmic}[1]
\Require ES actor $\phi_{\mathrm E}$, critics $\psi_{\mathrm E},\psi_C$, multiplier $\lambda$; fixed MLB actor $\phi_{\mathrm M}$; service limit $V_{\max}$
\Ensure Validated actor pair, or no deployment
\State Initialize checkpoint set $\mathcal C$ with the supplied ES actor
\State Run Algorithm~\ref{alg:training} with MLB fixed; update only ES networks and $\lambda$, and retain checkpoints in $\mathcal C$
\State Evaluate each checkpoint with $\phi_{\mathrm M}$ on validation cycles disjoint from training and final evaluation
\State Set $\mathcal C_{\mathrm{feas}}=\{\phi\in\mathcal C:\bar V(\phi,\phi_{\mathrm M})\le V_{\max}\}$
\If{$\mathcal C_{\mathrm{feas}}=\emptyset$}
  \State Terminate without deployment
\EndIf
\State Deploy the checkpoint in $\mathcal C_{\mathrm{feas}}$ with the highest validation energy savings, paired with $\phi_{\mathrm M}$
\State Monitor degradation; repeat recalibration and validation if its measured average exceeds $V_{\max}$
\end{algorithmic}
\end{algorithm}

\begin{table}[t]
\centering
\caption{Ablations at $V_{\max}=0.05$ over $150$ cycles. ES: mean $\pm$ SD across five seeds.}
\label{tab:ablation}
\footnotesize
\setlength{\tabcolsep}{2pt}
\begin{tabular}{@{}lcccccc@{}}
\toprule
Variant & ES [\%] & $\bar V$ & $\bar H$ & $\Xi_{\mathrm{rev}}$ & $\bar V_{\theta=0}$ & $\Delta\theta$ \\
\midrule
ACCORD & $25.4\pm0.3$ & .045 & .012 & 32\% & .073 & $-1.13$ \\
CTDE & $26.1\pm1.0$ & .046 & .012 & 29\% & .075 & $-0.92$ \\
Global state & $25.8\pm2.5$ & .045 & .012 & 29\% & .072 & $-1.11$ \\
Shared reward & $22.9\pm2.1$ & .041 & .013 & 36\% & .059 & $-0.66$ \\
Symmetric $\lambda$ & $26.4\pm1.3$ & .046 & .012 & 29\% & .076 & $-1.25$ \\
$w_{\mathrm h}=0$ & $25.0\pm1.8$ & .041 & .012 & 31\% & .068 & $-1.26$ \\
PID $\lambda$ & $25.6\pm1.4$ & .043 & .012 & 31\% & .070 & $-1.30$ \\
\bottomrule
\end{tabular}

\smallskip
\begin{minipage}{\columnwidth}
\footnotesize
$\Delta\theta$: congested-hotspot CIO relative to active neighbors [dB]. Variant configurations are defined in the text.
\end{minipage}
\end{table}

\subsection{Ablation Study}
\label{subsec:ablations}

We evaluate how information access, reward design, and multiplier assignment affect ACCORD's performance (Table~\ref{tab:ablation}). Six variants are considered: \emph{CTDE} provides the global state to the critics while retaining each actor's own observation; \emph{global state} additionally provides it to the actors; \emph{shared reward} gives both agents $-(\bar{E}_t+w_{\mathrm{h}}H_t)$ and applies the service multiplier to both; \emph{symmetric $\lambda$} retains separate rewards but applies the multiplier to both agents; \emph{$w_{\mathrm{h}}=0$} removes the MLB handover penalty; and \emph{PID $\lambda$} replaces \eqref{eq:lambda_update} with a PID-based multiplier update using zero derivative gain~\cite{stooke2020responsive}. All variants retain the action spaces, hidden-layer architectures, and two control time scales. The symmetric-$\lambda$ variant isolates multiplier placement, while its comparison with the shared-reward variant evaluates reward design under the same penalty assignment.

\noindent\textit{Information access:} Additional global-state information provides no clear energy-saving benefit in the evaluated setting. CTDE changes savings by $+0.7$ percentage points, with a $95\%$ confidence interval of $[-0.1,1.6]$, and leaves degradation nearly unchanged. The standard deviation of savings across seeds increases from $0.3$ percentage points for ACCORD to $1.0$ for CTDE and $2.5$ for global-state actors. The observation statistics help explain why explicit configuration access offers limited benefit: positive load identifies activation with $99.998\%$ accuracy, compared with $68.5\%$ for always predicting active, and errors occur only on active cells serving no UE, consistent with Remark~\ref{rem:observability}. ES observations also explain $48\%$ of active-cell relative CIO variance.

\noindent\textit{Multiplier placement:} Applying the service multiplier only to ES achieves savings comparable to applying it to both agents, with lower variability across seeds. Symmetric multiplier assignment yields $26.4\pm1.3\%$ savings, compared with ACCORD's $25.4\pm0.3\%$. This supports the proposed assignment, in which MLB retains its direct penalty on service degradation. Removing the handover term leaves $\bar H$ near the mobility-induced level, indicating that this term has limited influence on the aggregate handover rate in the evaluated setting.

\noindent\textit{Reward design:} Retaining separate rewards improves energy savings relative to a shared reward under the same symmetric multiplier assignment, from $22.9\%$ to $26.4\%$. Relative to ACCORD, shared-reward MLB applies less negative offsets to congested hotspots ($-0.7$ versus $-1.1$~dB) and produces a smaller reduction in degradation relative to zero-CIO replay ($0.018$ versus $0.028$). These observations are consistent with the direct service-degradation penalty in the MLB reward encouraging redistribution that enables greater energy savings.

\noindent\textit{Multiplier update:} The tested PID configuration improves some adaptation outcomes but does not consistently improve service feasibility. It stabilizes earlier in most nominal-target seeds, yet only four policies satisfy the service limit, compared with all five under integral updates. At $V_{\max}=0.10$, it reduces the worst-seed degradation from $0.149$ to $0.109$, whereas at $V_{\max}=0.03$ it yields $\bar V=0.035$, with a $95\%$ confidence interval of $[0.033,0.037]$. We therefore retain the integral update.

\section{Conclusion}
\label{sec:conclusion}

We presented ACCORD for ES--MLB coexistence with distinct objectives and control time scales. A two-cell analysis identified myopic oscillations and limitations of load-based decisions, motivating an asymmetrically constrained Markov game. ACCORD implements this structure through decentralized learning with agent-specific critics and an ES-only service multiplier. Simulations demonstrated $25.4\%$ energy savings under the nominal service requirement, comparable to centralized control. Ablations supported the proposed architecture, while recalibration and validation achieved service-feasible operation for all tested cross-seed pairs. Future work will address additional interacting applications and improve service feasibility across traffic conditions and service requirements.

\bibliographystyle{IEEEtran}
\bibliography{refs_journal}

\end{document}